# Non-monotonic Superconducting Transition in YBCO Thin Films under Laser Irradiation

Jingya Guo[1,2], Yongqing Cai[1,2], Yunlong Liu[1,2], Zixuan Wu[1,2], Zixuan Ning[1,2], Ruohan Lv[1,2], Xiaofu Zhang[3], Zhongpei Feng[4], Jijun Zhao[5,6], Huimin Zhang[1,2#]

[1]Key Laboratory of Materials Modification by Laser, Ion and Electron Beams (Dalian University of Technology), Ministry of Education, Dalian 116024, China

[2]Department of Physics, Dalian University of Technology, Dalian, 116024, China

[3]National Key Laboratory of Materials for Integrated Circuits, Shanghai Institute of Microsystem and Information Technology, Chinese Academy of Sciences, Shanghai 200050, China

[4]Songshan Lake Materials Laboratory, Dongguan, Guangdong, China

[5]Guangdong Basic Research Center of Excellence for Structure and Fundamental Interactions of Matter, Guangdong Provincial Key Laboratory of Quantum Engineering and Quantum Materials, School of Physics, South China Normal University, Guangzhou 510006, China

[6]School of Physics, South China Normal University, Guangzhou 510631, China

[#]Correspondence to: huiminzhang@dlut.edu.cn

## Abstract

Laser-induced nonequilibrium dynamics in high-temperature superconductors offer a non-destructive approach to perturb the electronic, spin, and lattice degrees of freedom, and are essential for the development of next-generation high-performance devices. In this work, we fabricated high-quality YBCO thin films via pulsed laser deposition and systematically investigated their photoresponse under visible-light irradiation, integrating results from thickness-dependent (15–300 nm), wavelength-dependent (400–900 nm), and magnetic field-modulated experiments. Notably, the superconducting transition temperature ($T_c$) of the YBCO films exhibits two distinct dome-shaped regions with dual maxima as a function of laser irradiation power. The observed non-monotonic superconducting behavior is attributed to the synergistic effects of oxygen stoichiometry modulation, nonequilibrium carrier dynamics, and lattice dynamics. Our findings reveal rich nonequilibrium superconducting dynamics, manifested as a tunable double-dome $T_c$ evolution with laser power, and provide key insights into the competing interactions governing high-temperature superconductivity in YBCO.

Since the discovery of $YBa_2Cu_3O_{7-\delta}$ (YBCO) with a superconducting critical temperature ($T_c$) of ~92 K in 1987, it has emerged as a premier practical superconductor due to its superior critical parameters and mature fabrication processes. As a typical high-temperature superconductor (HTS), YBCO is a highly promising candidate for high-performance devices, such as superconducting nanowire single-photon detectors [1,2]. YBCO features an oxygen-deficient perovskite structure and exhibit high sensitivity to the oxygen content $\delta$, particularly with respect to the critical temperature $T_c$ and critical current density $J_c$ [3–5]. Optimial doping at $\delta=0.07$, gives a maximum $T_c$ of 92 K, while $\delta>0.55$, suppresses the superconductivity entirely[3]. Oxygen vacancies in YBCO are primarily located within the Cu-O chains sites ($O(1)$)[6], planar sites ($O(2)$ and $O(3)$), and bridging apical sites ($O(4)$) [7]. At high concentrations, oxygen vacancies tend to order within the Cu-O chains[8], whereas at low concentrations, especially near optimal doping, apical oxygen vacancies form[7]. The formation energy of these vacancies, which dictates their concentration and stability, is relatively low, often ranging between 1.35 and 1.91 eV for isolated, chain and planar vacancies[7]. Notably, these formation energies fall into the visible light energy range, meaning that laser illumination can energetically induce the excitation of oxygen vacancies.

For intense light pulses with energy exceeding the superconducting energy gap, suppression of superconductivity is anticipated. However, in the case of HTS YBCO, experimental evidence has demonstrated that light can enhance superconducting $T_c$, particularly in underdoped YBCO. This enhancement process involves light-activated migration of oxygen atoms and charge transfer from CuO chains to $CuO_2$ planes, which is associated with persistent photoconductivity and photoinduced superconductivity[9–11], analogous to the effect of chemical doping. Moreover, photoinduced transient superconductivity[12,13] is frequently linked to the resonant excitation of specific phonon modes (e.g., the in-plane Cu-O stretching mode or an apical oxygen mode relative to the $CuO_2$ planes[14]).

Nevertheless, challenges remain in elucidating the mechanism of the photoresponse of high-temperature superconductivity, especially in optimally doped YBCO films. Laser-induced nonequilibrium dynamics can non-destructively perturb the electronic, spin, and lattice degrees of freedom, providing access to information inaccessible via traditional equilibrium measurements. Moreover, the photoresponse of YBCO is critical for the high-performance superconductor devices. Here, we report the growth of high-quality YBCO films on MgO(001) substrates via pulsed laser deposition (PLD). We systematically investigate the photoresponse of YBCO films under laser irradiation and establish a two-dome superconducting phase diagram.

The YBCO films were deposited on polished MgO (001) substrates via PLD. A KrF excimer laser ($\lambda$ = 248 nm) was focused onto a sintered YBCO target, generating a luminous plasma plume. Energetic species in the plume were directed toward a heated MgO(001) substrate held at ∼750 °C. Growth was performed in an oxygen atmosphere (10 ~ 50 Pa) to maintain the correct stoichiometry and crystallinity of the YBCO films. The substrate was mounted on a heater stage, and the target was rotated to ensure uniform ablation. YBCO films with thicknesses ranging from 15 to 300 nm were prepared using this process. Structural characterization was performed via X-ray diffraction (XRD) using Cu $K_\alpha$ radiation ($\lambda$ = 1.54 Å). Cross-sectional YBCO thin film samples were prepared using a focused ion beam (FIB) and characterized by scanning transmission electron microscopy (STEM) with a JEM-ARM300F2 instrument. In-plane four-point probe electrical transport measurements were performed in a PPMS DynaCool-14T system using silver paint and Al wire contacts (Fig. S1). For illumination experiments, the system was coupled with visible-wavelength lasers using an optical setup, with a laser spot size of 5.9 mm in radius and laser intensity calibrated in Fig. S2.

The thicknesses of the YBCO films were determined from cross-sectional TEM images (Figs. 1(b) and 1(c)). The annular dark-field (ADF) STEM image presented in Fig. 1(d) verifies the high crystalline quality of the YBCO film. Figure 1(e) displays the XRD pattern of the 300 nm-thick YBCO/MgO film. Well-defined (00*l*) diffraction peaks of YBCO and the (002) peak of the MgO substrate confirm predominant *c*-axis epitaxial growth. Additionally, (100) and (200) diffraction peaks originating from *a*-axis-orientated YBCO grains are marked with asterisks, while the symbol *#* labels the presence of the $Y_2O_3$ phase (PDF card PDF card 97-064-7653). The coexistence of *c*-axis and *a*-axis orientations is further validated by TEM characterization of interfacial crystallites (Fig. S3). The volume fraction of *c*-axis orientation is estimated to be 99.95% (Supplementary Note 1). Using Bragg's law, the *c*-axis lattice parameters were determined to be 11.714 Å and 11.697 Å for the 300 nm and 15 nm YBCO films, respectively (Fig. S4). The slightly smaller *c*-axis length of the 15 nm film, compared with the 300 nm film, indicates a stronger in-plane tensile strain in the thinner film.

The temperature-dependent resistance ($R$-$T$) curves for the 300 nm and 15 nm thick YBCO films exhibit well-defined superconducting transitions, as shown in Fig. 1(f). The YBCO films are optimally doped, as evidenced by the linear temperature dependence of resistance in the range of 130–300 K. The pseudogap temperature $T^*$=130 K is determined from the downward deviation of the resistive curve from the linear behavior[15,16]. In Fig. 1(g), the superconducting transition temperatures are extracted as $T_c^{onset}$=86.57 K, $T_c^{zero}$=81.34 K for the 300 nm YBCO/MgO film and $T_c^{onset}$=82.10 K, $T_c^{zero}$=67.75 K for the 15 nm YBCO/MgO film. Here, the $T_c^{onset}$ and $T_c^{zero}$ are defined by as the intersection of the resistive transition curve with the extrapolated normal-state resistance and the zero-resistance baseline, respectively.

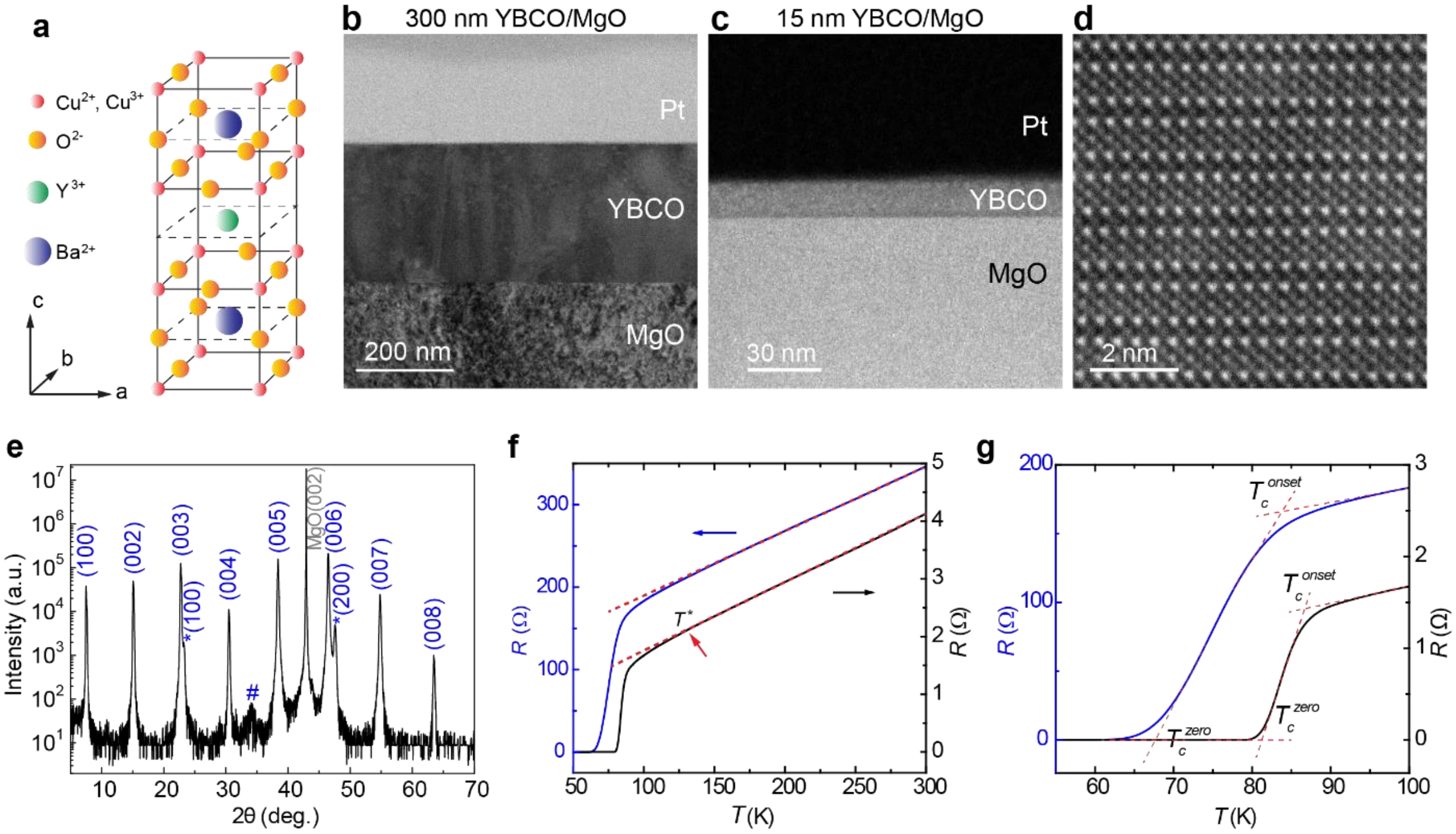

**Figure 1. YBCO films grown by pulsed laser deposition on MgO(001) substrates**. (a) Crystal structure of YBCO. (b) Cross-sectional TEM image of the 300 nm-thick YBCO/MgO film. (c) Cross-sectional TEM image of the 15 nm-thick YBCO/MgO film. (d) Atomic resolution HAADF-STEM image of a cross-sectional region of the YBCO films. (e) XRD pattern of the 300 nm-thick YBCO films deposited on MgO(001), shown in semi-logarithmical scale, with indexed diffraction peaks of YBCO (blue) and MgO (gray). Diffraction peaks labeled (00*l*) and *(*l*00) correspond to *c*-axis and *a*-axis orientations, respectively, while the symbol # denotes weak singal from the secondary $Y_2O_3$ phase. (f) Resistance ($R$) vs. temperature ($T$) for the 300 nm and 15 nm-thick YBCO/MgO films. The red dotted lines is the result of linear fits. The temperature where the deviation from linearity occurs is indicated as $T^*$. (g) $R$ vs. $T$ magnified for lower temperature, with $T_c^{onset}$ and $T_c^{zero}$ determined from the intersection points of the resistive transition curves.

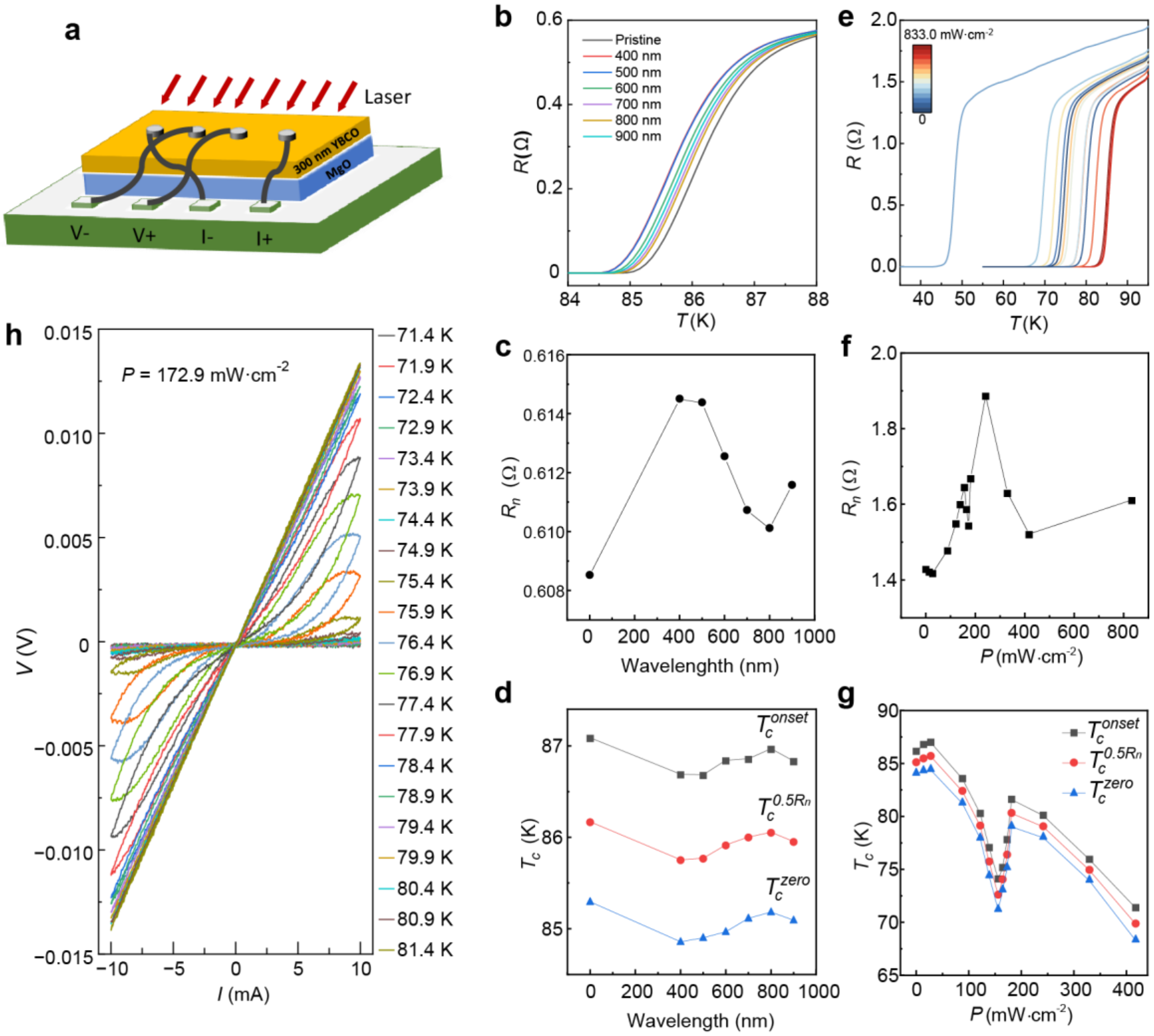

**Figure 2. Laser irradiation effects on a 300 nm thick YBCO film.** (a) Schematic diagram of the experimental setup for laser irradiation. (b) $R$-$T$ curves under laser illumination with wavelengths ranging from 400 to 900 nm. (c) Normal-state resistance $R_n$ (at 90 K) as a function of laser wavelength. (d) Superconducting transition temperatures $T_c^{onset}$, $T_c^{0.5Rn}$, $T_c^{zero}$ extracted from (b). (e) $R$-$T$ curves under 532 nm laser illumination with power densities ranging from 0 to 833.0 mW·cm$^{-2}$. (f) $R_n$ (at 90 K) as a function of laser power density. (g) $T_c^{onset}$, $T_c^{0.5Rn}$, $T_c^{zero}$ extracted from (e). (h) $I$-$V$ curves under 532 nm laser illumination at a power density 172.9 mW·cm$^{-2}$.

Next, we investigate the superconducting characteristics of YBCO films under laser irradiation, as schematically illustrated in Fig. 2(a). We first examine a 300 nm-thick YBCO film under laser wavelengths ranging from 400 to 900 nm with constant power (Fig. 2(b)). Laser illumination induces a noticeable separation between the temperature-dependent resistance curves. Control experiments with different ramping rates can eliminate the issue of inaccurate thermocouple temperature measurements (Fig. S5). The variation of the normal-state resistance $R_n$ (measured at 90 K) is shown in Fig. 2(c). The superconducting transition temperatures, including $T_c^{onset}$, $T_c^{zero}$ and $T_c^{0.5}$ (defined as the temperature corresponding to $R = R_n/2$), are extracted and plotted in Fig. 2(d). As we can see, with increasing incident laser wavelength, the superconducting $T_c$ first increases, reaches a maximum at $\lambda$=800 nm, and then decreases. Notably, the variation trend of $T_c$ (Fig. 2(d)) is opposite to that observed for $R_n$ (Fig. 2(c)). A shorter laser wavelength corresponds to higher photon energy, which more effectively breaks Cooper pairs, thereby expectedly suppressing the superconducting $T_c$. However, an anomalous behavior emerges at $\lambda$ = 900 nm, with possible reason discussed later.

We further fixed the laser wavelength at 532 nm where a largely suppressed $T_c$ is observed and performed *R-T* measurements under varying power densities (0–833.0 $mW \cdot cm^{-2}$, Fig. 2(e)). As shown in Fig. 2(f), the $R_n$ at 90 K reveals distinct nonmonotonic behavior. The extracted $T_c$ values are plotted in Fig. 2(g). $T_c^{onset}$ first undergoes a slight enhancement from 86.1 K to 87.1 K at low power densities (up to 27.7 $mW \cdot cm^{-2}$). Further increasing the laser intensity suppresses $T_c^{onset}$ to a minimum of 71.2 K at 155.9 $mW \cdot cm^{-2}$. Subsequently, upon increasing the intensity to 181.4 $mW \cdot cm^{-2}$, $T_c^{onset}$ rapidly recovers to 81.6 K. A second suppression of $T_c$ is observed at higher intensities. $T_c^{zero}$ and $T_c^{0.5Rn}$ exhibit a similar trend (Fig. 2(g)). We also measured the *I–V* characteristics over the superconducting transition ranging 71.4–81.4 K (Fig. 2(h)) with 532 nm laser power at 172.9 $mW \cdot cm^{-2}$. These *I–V* curves can be classified into three categories (Fig. S6). Below $T_c^{zero}$, horizontal *I–V* curves indicate a zero-resistance state. Above $T_c^{onset}$, linear *I–V* curves with a positive slope indicate the disappearance of superconductivity and entry into the Ohmic regime. Near the superconducting transition temperature, the *I–V* curves exhibit hysteretic loops and nonlinear behavior, reflecting the competition between superconducting phase coherence and normal-state fluctuations arising from multiple superconducting regions or weak-link effects[17].

These phenomena are also commonly observed in superconducting wires due to the formation and evolution of self-stabilizing hot spots under light illumination[18,19]. In our experiments, the photovoltaic effect is negligible, as no variation of $I–V$ curves or open circuit voltage is observed even at the maximum laser intensity. This indicates a relatively low concentration of oxygen defects in the YBCO films[20].

To study the thickness dependence, we turned to a 15 nm-thick YBCO/MgO film (Fig. 3(a)). Similarly, irradiation with 532 nm laser light of varying power densities induces distinct changes in the superconducting transition (Fig. 3(b)). The evolution of the superconducting transition temperatures with laser power density is summarized in Fig. 3(c). $T_c^{onset}$ first increases slightly from 81.7 K to 82.1 K, then decreases rapidly to 75.9 K at a power intensity of 155.9 $mW \cdot cm^{-2}$. Further increasing the laser intensity to 241.8 $mW \cdot cm^{-2}$ leads to a recovery of $T_c^{onset}$, which reaches a second peak of 79.1 K. With continued increases in laser power density, $T_c^{onset}$ gradually decreases. The 15 nm-thick YBCO film exhibits a similar evolution with incident laser intensity to the 300 nm-thick counterpart, but with a less pronounced suppression of superconductivity. This behavior points to the intrinsic complex carrier dynamics in YBCO films under photoexcitation, rather than effects originating from substrate interactions.

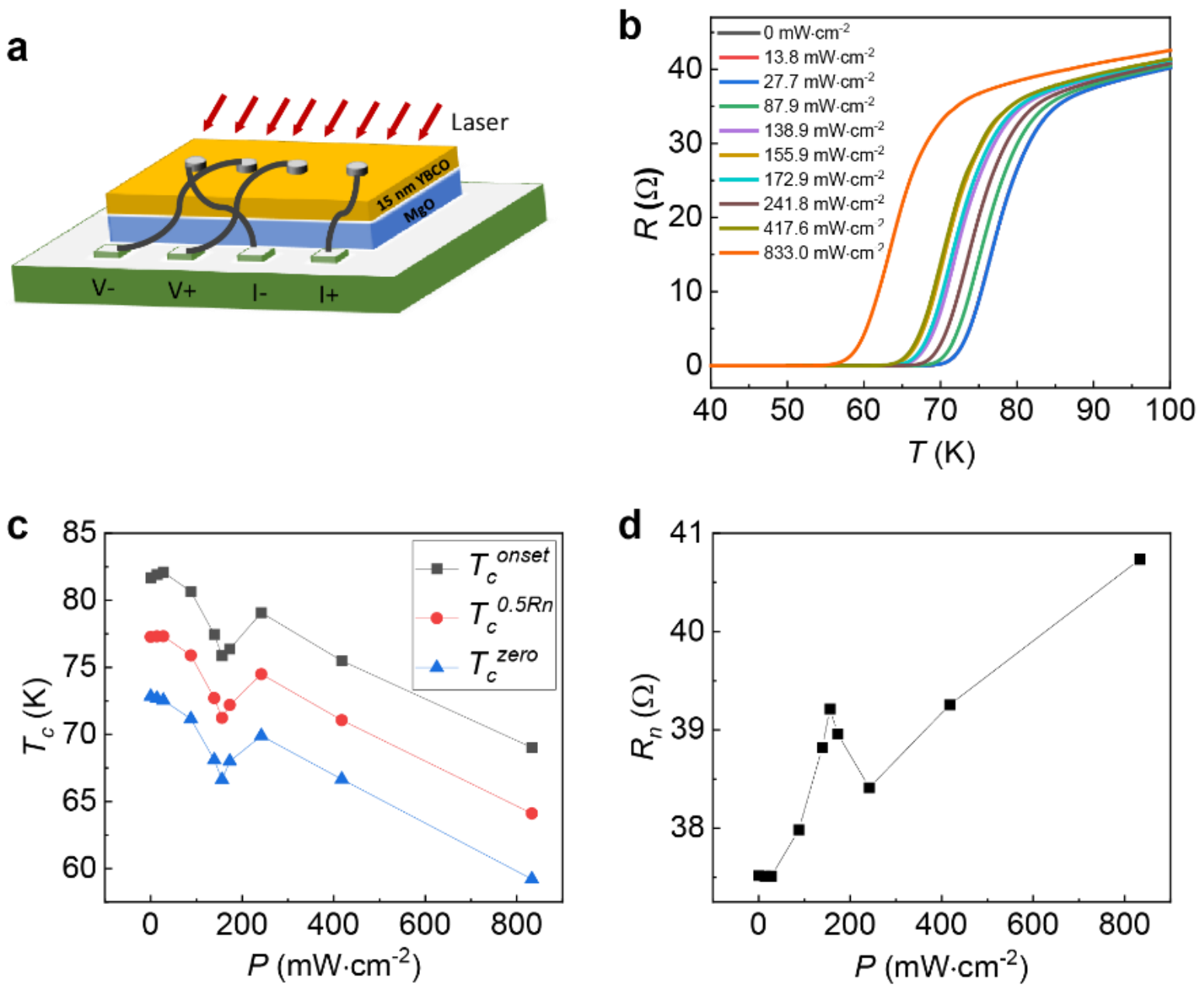

**Figure 3. Laser irradiation effects on a 15 nm-thick YBCO film.** (a) Schematic of the experimental setup. (b) *R-T* curves under 532 nm laser illumination with power densities ranging from 0 to 833.0 $mW \cdot cm^{-2}$. (c) Superconducting transition temperatures $T_c^{onset}$, $T_c^{0.5Rn}$, and $T_c^{zero}$ extracted from (b). (d) Normal-state resistance $R_n$ at 90 K as a function of laser power density.

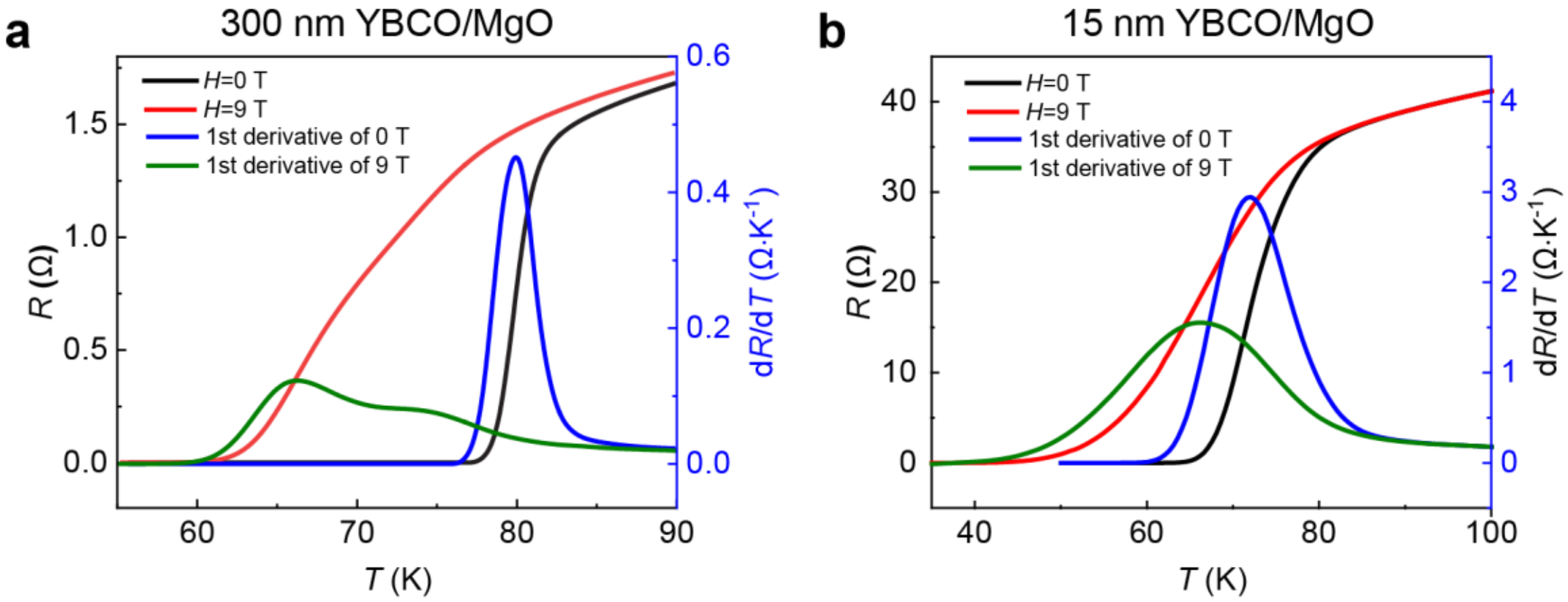

**Figure 4. Laser-irradiated YBCO films under magnetic fields.** (a) *R-T* curves of 300 nm-thick (a) and 15 nm-thick (b) YBCO thin films measured under 532 nm laser irradiation at a power density of 172.9 $mW \cdot cm^{-2}$. Both panels show zero-field (0 T, black curve) and magnetic field ($H$ = 9 T, red curve) conditions, along with their corresponding differential curves ($dR/dT$).

To gain further insight into the superconducting behavior under laser irradiation, we applied the magnetic fields to YBCO films illuminated by a 532 nm laser at a power density of 172.9 $mW \cdot cm^{-2}$. For the 300 nm-thick YBCO films (Figs. 4(a) and S6), applying a magnetic field of $H$ = 9 T significantly broadens the superconducting transition, with concurrent suppression of $T_c^{onset}$ and $T_c^{zero}$. Analysis of the first derivative of the *R-T* curves ($dR/dT$) reveal a single bump-like feature at $H$ = 0 T, whereas two distinct bumps emerge at $H$ = 9 T. For $H$ = 0 T, the peak position of the bump corresponds to $T_c^{0.5Rn}$, while the two distinct bumps observed at $H$ = 9 T indicate kinks in the superconducting transition. Identical experiments were performed on a 15 nm-thick YBCO films for comparison (Fig. 4(b)). In contrast to the 300 nm-thick counterpart, the application of a 9 T magnetic field does not alter the normal-state resistance relative to the dark condition. The $dR/dT$ curves exhibit only one bump-like feature, regardless of the magnetic field. The penetration depth of the 532 nm laser in YBCO has been reported to be 70–80 nm[21]. Consequently, the 15 nm YBCO film is fully penetrated by the laser, whereas only approximately one-fourth of the 300 nm YBCO film is penetrated. Therefore, the appearance of two humps in the 300 nm YBCO film likely arises from contributions from both the intrinsic superconducting film and the region within the laser penetration depth, with the magnetic field further enhancing photon-induced vortex–antivortex pairs[22,23] and amplifying the difference between the intrinsic superconducting YBCO and the laser-irradiated region.

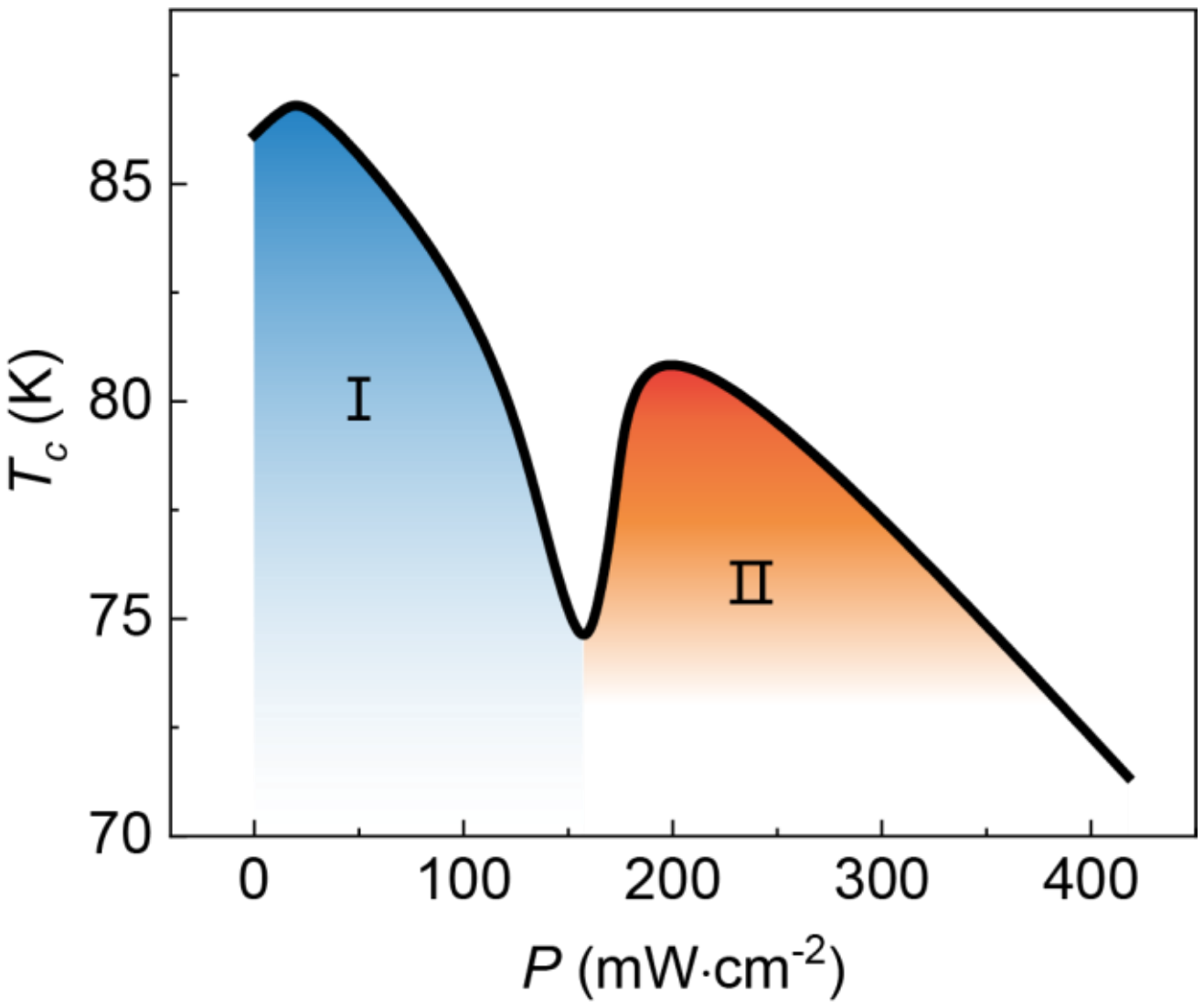

**Figure 5. Superconducting phase diagram of YBCO films under laser irradiation as a function of laser power density.** The data are derived from the $T_c^{onset}$ values of 300 nm-thick YBCO films.

The dependence of the critical superconducting $T_c$ on laser power density $P$ is summarized in Fig. 5, integrating the key observations from both 300 nm and 15 nm thick YBCO films (Figs. 2(g) and 3(c)). As we can see, the $T_c$ exhibits a nonmonotonic evolution with laser intensity, featuring two distinct extrema that form a double-dome structure (Domes I and II), a behavior consistent across both film thicknesses, though the 15 nm film shows a less pronounced superconducting suppression, confirming the intrinsic nature of this dynamics (rather than substrate-induced effects, as discussed earlier). At low laser intensities, $T_c$ increases slightly to a maximum, defining Dome

I. This is also confirmed in previous work where a slight increase of $T_c$ with laser power ranging from 1 to 4 mW in 100 YBCO/$SrTiO_3$ film[9]. A subsequent increase in laser power reduces $T_c$ to a minimum, after which a second dome (Dome II) emerges, with the peak position and suppression degree varying with film thickness, reflecting the influence of dimensionality on nonequilibrium dynamics.

Here we discuss the underlying mechanism for the photoresponse of YBCO films. The initial $T_c$ enhancement in Dome I is likely attributed to laser-induced oxygen diffusion and optimization of the oxygen content ($\delta$) in $YBa_2Cu_3O_{7-\delta}$, which strongly modulates superconductivity[3–5]. Concurrently, laser excitation induces Cooper pair breaking and electron thermalization, leading to superconducting suppression, collectively accounting for the balance of effects in Dome I. This competition is further corroborated by the wavelength-dependent results (Fig. 2(d)), where shorter wavelengths with higher photon energy disrupt Cooper pairs more effectively, inducing a reduction in $T_c$, while an anomalous feature at $\lambda$ = 900 nm points to phonon-resonant effects that may perturb this balance. A preliminary conjecture for this anomaly is that the photon energy of the 900 nm laser (1.38 eV) likely matches the energy level of oxygen vacancy defects in YBCO films[7], triggering the selective excitation of defect-associated carriers. These carriers modulate the local electron correlation and oxygen stoichiometry in the vicinity of defects, thus deviating from the typical trend of $T_c$ suppression dependent on photon energy.

With further increases in laser intensity, the subsequent $T_c$ recovery and re-suppression form Dome II, whose origin is presumably driven by the competition between nonequilibrium carriers and lattice dynamics, insights gleaned from magnetic field experiments (Fig. 4). For the 300 nm film, a 9 T magnetic field induces two bumps in the $\mathrm{d}R/\mathrm{d}T$ curves, indicative of complex vortex dynamics[22,23], which may interact with laser-induced nonequilibrium states to shape Dome II. In contrast, the 15 nm film retains a single bump in $\mathrm{d}R/\mathrm{d}T$ under magnetic field, suggesting weaker vortex effects and a more dominant role of carrier-lattice coupling in its double-dome behavior. Note that heat dissipation in YBCO also plays a critical role in sustaining this nonmonotonicity, which enables rapid dissipation of photon-absorbed heat, preventing cumulative heating that could mask the intrinsic nonequilibrium effects. The fast energy relaxation within the YBCO electronic system further mitigates thermal perturbations, ensuring the observed double-dome structure reflects genuine nonequilibrium dynamics rather than thermal artifacts. Notably, the inverse trend between $T_c$ (Fig. 2(d)) and normal-state resistance ($R_n$, Fig. 2(c)) also corroborates this mechanism, as photon-induced quasiparticle excitations and oxygen vacancy formation (in the visible laser range[14]) alter $R_n$ while suppressing superconductivity. It is worth noting that the possibility of localized laser-induced heating or hotspot effects cannot be quantitatively excluded and the precise interplay between oxygen diffusion, quasiparticle excitations, lattice dynamics, and vortex effects in shaping the double-dome structure remains unclear, particularly the origin of the second recovery in Dome II. This necessitates future theoretical and experimental efforts to track nonequilibrium carrier dynamics to fully elucidate these phenomena.

In summary, we fabricated high-quality YBCO thin films via PLD and systematically investigated their superconducting photoresponse under laser irradiation, integrating results from thickness-dependent (15–300 nm), wavelength-dependent (400–900 nm), and magnetic field-modulated experiments. Our findings reveal rich nonequilibrium superconducting dynamics manifested as a thickness-tunable double-dome $T_c$ evolution with laser power, providing key insights into the competing interactions that govern high-temperature superconductivity in YBCO.

## Supplementary Material

Supplementary Note 1. Calculation of the *c*-axis orientation fraction; Figure S1. Setup of the sample holder; Figure S2. Laser power density calibration results; Figure S3. Crystalline orientation of YBCO films on MgO(001) substrates; Figure S4. $2\theta-\omega$ XRD scans of the (005) reflections of 300 nm and 15 nm thick YBCO/MgO films; Figure S5. Control experiments under 532 nm laser illumination at a power density of 172.9 $mW \cdot cm^{-2}$; Figure S6. Classification of *I-V* curves based on the superconducting transition of 300 nm YBCO/MgO films under 532 nm laser illumination at a power density of 172.9 $mW \cdot cm^{-2}$; Figure S7. Temperature-dependent resistance of 300 nm-thick YBCO/MgO films

## Acknowledgements

We acknowledge support from the National Key Research and Development Program of China (2023YFB3809600), National Natural Science Foundation of China (Grant No. T2495211, 12304210), Young Top Talents in “Xingliao Talent Program” of Liaoning province (XLYC2403120), Open Research Fund Program of the State Key Laboratory of Low-Dimensional Quantum Physics, and Xiaomi Young Talents Program.

# AUTHORDECLARATIONS

## Conflict of Interest

The authors have no conflicts to disclose.

# DATA AVAILABILITY

The data that support the findings of this study are available from the corresponding authors upon reasonable request.